\documentclass[letterpaper]{article} 
\usepackage{aaai2027}  
\usepackage[hyphens]{url}  
\usepackage{graphicx} 
\usepackage{natbib}  
\usepackage{caption} 
\usepackage[T1]{fontenc}
\usepackage[utf8]{inputenc}
\usepackage{booktabs}
\usepackage{amsmath}
\usepackage{multirow}
\usepackage{array}
\usepackage{tikz}
\usetikzlibrary{positioning,arrows.meta,calc}

\newcommand{\ctrl}{\textsc{control}}
\newcommand{\add}{\textsc{additional}}
\newcommand{\opus}{Opus}
\newcommand{\flash}{Flash-Lite}
\newcommand{\opusid}{\texttt{claude-opus-5}}
\newcommand{\flashid}{\texttt{gemini-3.1-flash-lite}}

\title{What the Trading Desk Knows: Knowledge and Practice Gaps\\in LLM Option Valuation}
\author{
    Abhinav Arora\textsuperscript{\rm 1},
    Nandan Seth\textsuperscript{\rm 1},
    Min Heo\textsuperscript{\rm 1},
    Neisarg Dave\textsuperscript{\rm 2}
}
\affiliations{
    \textsuperscript{\rm 1}Columbia University\\
    \textsuperscript{\rm 2}Independent Researcher
}
\nocopyright

\begin{document}
\maketitle

\begin{abstract}
Adding a reference document to the prompt is a common way to fix a language model's errors on technical calculations. We ask what such a document must contain to help. We separate two causes of error: a \emph{knowledge gap}, where the model does not know the method, and a \emph{practice gap}, where several valid methods exist and the answer depends on which one a trading desk uses in practice, a choice the question never states. We test \opusid{} and \flashid{} on 65 option-valuation questions covering volatility surfaces, lattice pricing and higher-order Greeks. Each question is asked twice, with and without one inserted document, and graded against a reference answer fixed before any model call.

The two models need different things from the document. It closes \flash{}'s knowledge gaps on the Greek questions, which \opus{} already answers correctly without it. It closes \opus{}'s practice gaps on the surface and lattice questions, where \opus{} knows the method but not which convention to use; on the lattice questions \flash{} stays wrong either way. \opus{}'s lattice failures are refusals: it finds the gap in the question and names the standard fix, but applies it only once the document states the convention. We also find that a model's own numerical self-check catches a missing formula but often misses a misread question. As models get stronger, what they need from a document shifts from methods to conventions.
\end{abstract}

\section{Introduction}

External documents often improve how well large language models perform on technical tasks. But a gain in accuracy does not tell us \emph{what} the document supplied. It may have supplied missing technical knowledge, or it may have settled a convention the question left open. The difference matters in option valuation, because the contract and market inputs often do not determine a unique number until conventions for interpolation, extrapolation or numerical method are fixed.

Here is an example from our volatility-surface questions. The strike of a European call falls below the lowest strike in the implied-volatility table. The question gives the contract and the formulas for two sensitivities, and asks for their product $Q$, which depends on how the table is extrapolated. With only the base corpus of three lecture notes, \opus{} interpolates bilinearly, holds the wing flat, and reports $Q = 78.61$. The trading desk's reference value is about $14.01$. When the prompt also contains a short document stating the trading desk's convention, \opus{} interpolates total variance linearly in $m$, extrapolates with the boundary slopes, and reports $Q = 14.0075$, matching the reference to twelve digits. Nothing else in the prompt changed. The model already had the formulas; what it lacked was the trading desk's extrapolation rule.

We call these two situations knowledge gaps and practice gaps. In a \emph{knowledge gap} the model cannot produce a formula or method the question needs. A document can supply it, but it adds little for a model that already knows the method. A \emph{practice gap} is what a trading desk knows from practice and the question never states: the question allows several valid implementations and does not say which is intended, for example a trading desk's extrapolation rule. A model can then know every method and still miss the trading desk's number, and more capability does not help, because the missing information is not in the question. Both gaps can be addressed with documents, through retrieval \citep{lewis2020rag} or by inserting them into the prompt. What differs is what the document contributes: the method, or the choice between methods. Across our two models, the two kinds of gap respond to documents in opposite ways.

We study this with a paired design. Each of 65 questions is asked twice: in a \ctrl{} prompt built on a base corpus, and in an \add{} prompt that adds one document, the additional corpus, on top of the same base corpus. Option valuation suits this design because every reference answer is the output of a specified computation that can be reproduced to machine precision, and every convention has a known alternative. The reference answers, the grader and the tolerances are all fixed before any model call.

The questions are written like a trading desk's own valuation note. Such a note fixes most of what a practitioner needs and leaves the rest to house practice that the reader is assumed to know; this kind of under-specification is normal. Most of the choices in each question were set with practitioners. There are three families. Seven volatility-surface questions leave the wing rule open. Six lattice-pricing questions, on a two-factor Heston lattice and a Dupire local-volatility tree, leave a grid repair and a step size open. Fifty-two higher-order Greek questions leave the formula, or the quantity to differentiate, open. Every question runs on both models under both prompts.

We call a question a \emph{paradigm pass} when the model fails or refuses on \ctrl{} and is correct on \add{}: the document closed a gap the question left open. A question that is not a paradigm pass falls into one of two cases, and we keep them apart throughout. If the model is already correct without the document, it is a \emph{pass on first shot}; there was no gap to close. If the model is wrong with and without the document, it is a \emph{failure to the end}. Table~\ref{tab:paradigm} summarises the three outcomes.

\begin{table}[t]
\centering
\small
\setlength{\tabcolsep}{4pt}
\begin{tabular}{@{}>{\raggedright\arraybackslash}p{1.7cm}>{\raggedright\arraybackslash}p{2.15cm}>{\raggedright\arraybackslash}p{3.05cm}@{}}
\toprule
Outcome & \ctrl{} $\to$ \add{} & What it means \\
\midrule
Paradigm pass & fail or refuse $\to$ correct & the document closed a gap the question left open \\
\addlinespace[2pt]
Pass on first shot & correct $\to$ correct & there was no gap for the document to close \\
\addlinespace[2pt]
Failure to the end & wrong $\to$ wrong & the document did not close the gap \\
\bottomrule
\end{tabular}
\caption{The three outcomes of the paired design. The last two both count as paradigm failures, for opposite reasons, so we always report them separately.}
\label{tab:paradigm}
\end{table}

The two models turn out to be almost complementary. \opus{} has 13 paradigm passes (the surface and lattice questions) and passes all 52 Greek questions on first shot. \flash{} has 59 paradigm passes (the surface and Greek questions) and fails all six lattice questions to the end. On the surface questions both models make the same mistake: they use a reasonable wing rule that is not the trading desk's. On the lattice questions \opus{} refuses. It shows that the prescribed grid spacing forces a negative transition probability, names the standard fix, and then declines to use it. \flash{} instead replaces the lattice with a Black--Scholes price. A document that states the convention and tells the model to proceed turns \opus{}'s refusals into answers within 0.01 basis points on the Heston questions. The same document leaves \flash{} where it was, moving it 2.6 basis points on an error of about 1,100. The type of gap also shows up in the output. Every Greek question asks for an analytic value and a finite-difference check. On \flash{}, the check disagrees with the analytic value in all 12 questions where the formula was unknown, but in only 22 of the 40 where the question was misread, because a misreading affects both the formula and the check.

Our contributions are: (1)~a method for identifying gaps in the knowledge a model needs to answer a valuation question, from two prompts that differ by one document (\S\ref{sec:design}); (2)~a 65-question diagnostic set, with every prompt, response, program and reasoning trace recorded (\S\ref{sec:data}); (3)~the complementarity result and a taxonomy of the gaps behind it (\S\ref{sec:results}); and (4)~transcript evidence that \opus{}'s lattice refusals reflect a decision not to apply a fix it already knows, and that a document stating the convention reverses that decision (\S\ref{sec:transcripts}).

\section{Related Work}

\paragraph{Numerical reasoning in finance.} Financial reasoning benchmarks grade multi-step calculations over filings, tables and dialogue: FinQA \citep{chen-etal-2021-finqa}, TAT-QA \citep{zhu-etal-2021-tatqa}, ConvFinQA \citep{chen-etal-2022-convfinqa}, DocMath-Eval \citep{zhao-etal-2024-docmath} and FinanceBench \citep{islam2023financebench}, which also evaluates retrieval over filings. The closest to our work is FinanceMATH \citep{zhao-etal-2024-financemath}, whose problems need domain knowledge the question does not state; adding that knowledge to the prompt raises one model's accuracy from 47.5\% to 54.5\%. These benchmarks report an accuracy and how it changes. We use derivative valuation instead, so that each answer is exact and each failure can be traced to a formula, a convention or a method, and we measure the document's effect on each question.

\paragraph{Context versus parametric memory.} Retrieval helps most for facts a model is unlikely to have memorised \citep{mallen-etal-2023-trust}. When the context conflicts with what the model believes, the outcome depends on how coherent the context is and how strong the belief \citep{longpre-etal-2021-entity,xie2024chameleon,wu2024clasheval,xu2024knowledgeconflicts}, and irrelevant context can hurt \citep{shi2023distracted,yoran2024robust}. Our surface questions are a case this work does not fully cover: the model's prior is a \emph{valid} convention, the context holds the \emph{required} one, and nothing signals a conflict. The position of a document in a long prompt also matters \citep{liu-etal-2024-lost}; ours is fixed within each family.

\paragraph{Underspecification, clarification and abstention.} Language models rarely represent ambiguity \citep{liu-etal-2023-afraid} and usually answer an ambiguous question under one reading without comment \citep{min2020ambigqa}. They often cannot tell which missing fact would make a problem solvable \citep{li2025questbench}. Related work asks when a model should ask for that fact \citep{kuhn2023clam,zhang-choi-2025-clarify} or decline an unanswerable problem \citep{sun-etal-2024-umwp}. Abstention is studied mostly for factual questions and calibration \citep{kadavath2022know,wen-etal-2025-abstention}, and over-refusal of harmless requests \citep{rottger-etal-2024-xstest,cui2025orbench}. Our lattice questions are an extreme case: the model identifies the missing fact exactly and could supply it, but abstains anyway, and what changes its behaviour is not a clearer question but a convention stated in its context.

\paragraph{Self-verification.} Asking a model to check or refine its own answer helps on some reasoning tasks \citep{weng-etal-2023-selfverification,madaan2023selfrefine} but not others \citep{huang2024cannot,stechly2025selfverification,kamoi-etal-2024-selfcorrection}; agreement across samples is a related signal \citep{wang2023selfconsistency}. We find a clear negative case: a numerical check computed under the model's own reading of a question cannot detect that the reading was wrong.

\section{Design}
\label{sec:design}

\paragraph{Two prompts, one document.} For each question we send a \ctrl{} prompt and an \add{} prompt (Appendix~\ref{app:design} shows the pipeline). \ctrl{} contains a base corpus followed by the question. For the Greek and surface questions, the base corpus is three publicly available university lecture notes on options (about 61\,KB, or 18--26k input tokens depending on the tokenizer). For the lattice questions, which ran through a separate harness, it is the same three notes plus four short reference notes: three on Black--Scholes--Merton Greeks and one on valuing a contract when a market input is stale or missing (about 84\,KB in total). A preamble tells the model to use the corpus as its knowledge base and not to assume external tools. We return to the stale-input note in \S\ref{sec:transcripts}. \add{} is the same prompt with one document inserted, after the base corpus for the Greek and lattice questions and after the task description for the surface questions. For the lattice questions the inserted document varies: Heston~1 and Local vol~1 receive a 16.2\,KB prose method note, and the other four questions receive a worked example of about 10\,KB that applies the same conventions step by step instead of stating them. Before any call, a validator checks that removing the document from \add{} gives back \ctrl{} exactly, byte for byte. Each call is a fresh single-turn request.

\paragraph{The base corpus.} The base corpus is fixed general background on options, not a tutorial written for each question, and it is similar under both prompts.

\paragraph{The additional corpus.} The additional corpus is one document per question family, provided by the authors and based on the same method record as the reference answers. It states the convention the question leaves open and contains neither the reference answer nor a worked solution to the question asked.

\paragraph{Open choices and grading bands.} Most of the choices in each question were set with practitioners. Answers are graded within $\pm 0.1\%$ for Greeks and surfaces and $\pm 20$ basis points for lattices (1 bp is 0.01\% of the price). Both bands were set with practitioners as the margin within which two careful implementations of the same method would be considered to agree, and both were fixed before the first call. The results do not depend on the exact values: the two readings of each question differ by far more than the band, by 7\% to 621\% of $Q$ on the surface questions and by 69 to 2{,}306 bp on the lattice questions. Any band from a tight tolerance up to a few hundred basis points would grade the answers the same way. Both readings are priced before the run; \S\ref{sec:data} and Table~\ref{tab:separation} give the open choice and the gap between readings for each family.

\paragraph{Reference answers.} Every reference answer comes from a reference implementation run before the first model call and frozen with its hash: closed forms checked against high-precision finite differences for the Greeks, a surface engine that applies the trading desk's convention for the surface questions, and the lattice pricers themselves for the lattice questions. The grader only compares; it never recomputes. The question fixes the number of time steps and the spacing rule, so the answer belongs to that grid and we do not refine it; a finer grid would answer a different question.

\paragraph{Choices made by the lattice reference.} The lattice reference implementations make the choices a practitioner would make. For Heston, the question gives the volatility step as $dY = (\xi/2)\sqrt{dt}$. This step makes the middle branch probability negative at every node with drift, so the reference widens it to $dY = (\xi/2)\sqrt{3\,dt}$. Even then, 38 joint cells become negative once the correlation adjustment is added; the reference clips and rescales them. For local volatility, the quoted surface has three strikes and three maturities, nine numbers in total. The tree needs volatility outside that range at 20 of its 25 nodes, and the reference holds the last quoted value. The nine quotes do not say what to do there: holding the level, continuing the boundary slope and rolling the wing over all fit the data, and continuing the slope instead of holding the level moves the answer by 224 bp. We state the rule we used and do not claim it is the only reasonable one.

\paragraph{Guards and provenance.} Two checks run before any prompt is sent. The input guard removes the text of every allowed source from the assembled prompt and requires that only whitespace remains, which shows that nothing else is in the prompt. The leak check searches the prompt for the reference answer at four to eight decimal places, both as an absolute value and as a percentage. Each run records the exact prompt, the response, the reasoning trace where the provider returns one, and a manifest with the model, effort, generation settings, corpus file list, SHA-256 of every input, the guard results and the git revision. Provider request and response identifiers are stored where they were captured.\footnote{They were not captured for the \opus{} Greek and surface runs; the lattice runs and all \flash{} runs have them.} Infrastructure failures are logged and re-run.

\paragraph{Two answer formats.} The Greek and surface questions are answered with a single Python program that prints an analytic value, an independent central finite difference, and their absolute difference. We run the program and grade the analytic value at relative tolerance $10^{-3}$, with a self-check tolerance of $10^{-2}$. The outcomes are \textsc{pass}; \textsc{fail\_selfcheck}, where the program's own check disagrees with its analytic value; \textsc{fail\_value}, where the analytic value and the check agree with each other but not with the reference; and \textsc{fail\_execution}, \textsc{fail\_contract} or \textsc{fail\_no\_code}, where the program crashes, breaks the output format, or is missing. The lattice questions are answered in prose, without a code environment. We extract the price and grade it within $\pm 20$ bp; a reply with no price is recorded as indeterminate. The two formats are different experiments. Table~\ref{tab:main} shows them side by side but never combines them, and the lattice refusals in \S\ref{sec:transcripts} are refusals to compute by hand (see Limitations).

\paragraph{What we count.} A question is a \emph{paradigm pass} when the model fails or refuses on \ctrl{} and is correct on \add{} (Table~\ref{tab:paradigm}). Otherwise it is a \emph{pass on first shot}, where the model was already right without the additional document, or a \emph{failure to the end}, where it is wrong under both prompts. A pass on first shot is not a model failure, so we report the two cases separately throughout. We report counts, not rates (see Limitations).

\section{The 65 Questions}
\label{sec:data}

\paragraph{Surface (7).} Each question is a short valuation note for one European call on a dividend-paying stock. It gives the contract, a table of implied volatilities at a few moneyness ($m = K/S$) and maturity points, and the formulas for the premium-adjusted delta \citep{reiswich2010fx} and for Ultima, the third derivative of price with respect to volatility. The model reports $Q = \Delta^{\mathrm{PA}} \times \mathrm{Ultima}$. In each question the contract's moneyness falls outside the quoted range, so the table alone does not fix its volatility. Each question has one house convention: interpolate total variance $\sigma^2 T$ linearly in $m$, moneyness first, and beyond the last quote either hold it flat, continue the last slope, or apply a published wing slope $\beta$. Interpolating in total variance is standard practice \citep{gatheral2006volatility}; what to do beyond the last quote is not, and the three $\beta$ values ($-0.02$, $-0.112$, $-0.02735$) appear only in the document. Ultima changes sign far from the money, so a wing rule that shifts volatility by a few points can flip the sign of $Q$: the two readings of the seven questions differ by 7\% to 621\% of $Q$. The \add{} document is a 2.7--3.1\,KB ``Volatility Surface Interpolation Standard'', based on the same method record as the reference answers; it states the rule without applying it to any contract. Each of the seven questions is a different contract with its own volatility table.

\paragraph{Lattice (6).} A lattice prices an option by splitting time into $N$ steps, letting the underlying branch a few ways at each node, and rolling the payoff back from maturity; a trinomial lattice has three branches. There are three Heston questions (Heston 1--3) and three local-volatility questions (Local vol 1--3), each with its own contract and market. The Heston questions give Heston parameters, a quoted volatility grid, and a specification for a two-dimensional trinomial lattice in $(S, Y)$ with $Y = \sqrt{v}$ \citep{heston1993closed,nelson1990simple,kamrad1991multinomial}. The local-volatility questions ask for a Dupire local-volatility surface \citep{dupire1994pricing} and a Derman--Kani implied tree \citep{derman1994riding} rolled back to a price. Both fix the number of time steps ($N = 3$ or $4$) and ask for four decimals.

Both specifications are also incomplete in ways a practitioner would recognise and fix. The Heston spacing $dY = (\xi/2)\sqrt{dt}$ sets the step equal to the one-step standard deviation, which makes the middle branch probability negative at every node with drift. The correlation adjustment can make cells negative, and the specification gives no fix. Both specifications ask for a bivariate cubic spline on a grid of only two or three maturities, too few to fit one. The local-volatility questions also give no finite-difference step $h$ and describe only two branches of a trinomial roll-back. The open choice that sets the answer is how to repair a negative correlation cell for Heston, where the two repairs differ by 1,980, 2,306 and 177 bp on Heston 1--3, and which reference volatility sets the node spacing for local volatility (74, 83 and 69 bp on Local vol 1--3). The \add{} document for Heston~1 and Local vol~1 is a 16.2\,KB prose method note. For the other four it is a worked example of about 10\,KB that runs the method once, from start to finish, on its own market and for a contract no question asks about.

\paragraph{Greeks (52).} Each question asks for a higher-order Black--Scholes--Merton sensitivity \citep{black1973pricing,merton1973theory}, a second- to fourth-order derivative of the option price, at given parameters; closed forms for all of them are in textbooks \citep{haug2007complete}. Charm (7), Color (10) and Veta (10) are the maturity derivatives of Delta, Gamma and Vega, and $\partial\mathrm{Speed}/\partial T$ (5) and $\partial\mathrm{Zomma}/\partial T$ (8) are the maturity derivatives of two third-order Greeks; together these are the 40 time derivatives. The other 12 are Ultima (6), the third volatility derivative of price; dual Gamma (2), the second strike derivative; Speed (2) and Zomma (1), the spot and volatility derivatives of Gamma; and Vera (1), the volatility derivative of Rho. The \add{} document is a 1.2--5.4\,KB note on the Greek's family giving the closed form, the $d_1$, $d_2$ and Vega chain, and the units convention. All 52 are questions on which \flash{} is wrong without the document and right with it, which makes them a test of whether \opus{} needs the same help.

\paragraph{Models and settings.} \opusid{} ran with adaptive thinking at effort \emph{high}; \flashid{} ran at temperature 0 and top-$p$ 1. The Greek and surface runs use a system prompt asking for one Python program and nothing else; the lattice runs use none. Every cell is one sample, with no retries after a valid response. Output limits, thinking budgets and both prompts are in Appendix~\ref{app:prompt}.

\section{Results}
\label{sec:results}

\subsection{The two models are complementary}
\label{sec:complement}

Table~\ref{tab:main} gives the main result. \opus{} has paradigm passes on the seven surface and six lattice questions and on none of the 52 Greeks. \flash{} has paradigm passes on the surface questions and all 52 Greeks, and on none of the lattice questions. The models overlap only on the surface family.

\begin{table}[t]
\centering
\small
\begin{tabular}{@{}lrrr@{}}
\toprule
Family & $n$ & \opus{} & \flash{} \\
\midrule
Surface wing rule & 7 & 7 & 7 \\
Lattice: Heston, local vol & 6 & 6 & 0 \\
Higher-order Greeks & 52 & 0 & 52 \\
\midrule
Paradigm passes & & 13 & 59 \\
\bottomrule
\end{tabular}
\caption{Paradigm passes by family and model: the model fails or refuses on \ctrl{} and is correct on \add{}. Entries are counts of questions.}
\label{tab:main}
\end{table}

Each model scores 0 on one family in Table~\ref{tab:main}, for opposite reasons. \opus{} scores 0 on the Greeks because it needed no document: it is already correct on \ctrl{}, with a median relative error of $7.1\times10^{-14}$ and a maximum of $3.2\times10^{-12}$. \flash{} scores 0 on the lattice questions because the document did not help it: it is wrong under both prompts, by 286 to 6,852 bp. These are the two kinds of paradigm failure in Table~\ref{tab:paradigm}, and here the split is clean: every \opus{} failure is a pass on first shot, and every \flash{} failure is a failure to the end.

\subsection{What the document supplied}

Comparing each paradigm pass with its document gives six categories of open choice (Table~\ref{tab:taxonomy}). Five are practice gaps: the question allows two reasonable readings and the document picks one. The sixth is a knowledge gap: a formula the model did not know, which no reading of the question would have produced. We list it as a category because the set has twelve such questions, not because it is the same kind of gap.

\begin{table*}[t]
\centering
\footnotesize
\setlength{\tabcolsep}{4pt}
\begin{tabular}{@{}c>{\raggedright\arraybackslash}p{3.6cm}>{\raggedright\arraybackslash}p{2.1cm}>{\raggedright\arraybackslash}p{2.3cm}>{\raggedright\arraybackslash}p{2.2cm}>{\raggedright\arraybackslash}p{4.2cm}@{}}
\toprule
\# & Open choice & Rows & \opus{} & \flash{} & What the document had to supply \\
\midrule
1 & beyond the last quote & 7 surface & paradigm pass & paradigm pass & the trading desk's wing rule, including $\beta$ \\
2 & lattice spacing and its repair & 6 lattice & paradigm pass & failure to the end & the stretched spacing and the cell repair, and the instruction to use them \\
3 & which quantity, and in which time variable, to differentiate & 40 Greeks & pass on first shot & paradigm pass & the definition and the closed form \\
4 & finite-difference step and stencil & 3 lattice (local vol) & paradigm pass, to a floor & failure to the end & $h = 10^{-4}$ and a central stencil \\
5 & whether to answer at all & 6 lattice & paradigm pass & failure to the end & how to report a result under a stated substitution \\
6 & the formula was not known & 12 Greeks & pass on first shot & paradigm pass & the closed form itself \\
\bottomrule
\end{tabular}
\caption{Categories of open choice. Rows overlap: all six lattice questions fall under 2 and 5, and the three local-volatility ones also under 4. Categories 1--5 are practice gaps and 6 is a knowledge gap. The categories where \opus{} fails without the document (1, 2, 4, 5) account for exactly its 13 paradigm passes.}
\label{tab:taxonomy}
\end{table*}

\paragraph{Surface (category 1).} Without the document, \opus{} returns a self-consistent but wrong value on all seven questions, with relative errors from 0.4\% to 461\% and a median of 14.1\% (Table~\ref{tab:rows13}). Five of the seven programs say what they did in a comment or docstring: they hold the wing flat (``flat (clamped) extrapolation outside the nodes''), or in one case continue the last slope. With the document, all seven pass with relative error at most $2.1\times10^{-12}$.

\flash{} fails the same seven questions in different ways: three programs crash, three fail their own check, and one is self-consistent but wrong. It also passes all seven with the document. These are the only questions where one document closes the gap for both models, and what it supplies, a wing rule and in three cases a number, is a policy rather than a fact.

\paragraph{Greeks (categories 3 and 6).} On the twelve questions in category 6 (Ultima, dual Gamma, Speed, Vera, Zomma), \flash{} does not know the closed form. On the forty time derivatives in category 3, it misreads the question instead. For example, the Veta questions ask for ``$\mathrm{Veta}_T$ (defined as the rate of change with respect to the remaining time to maturity $T$)'' without saying \emph{of Vega}. All ten \flash{} Veta programs without the document compute Theta, the time derivative of the price, and none mentions Vega. On the first Veta question the program prints $-17.04$ as its analytic value and $+17.03$ as its check, against a reference of $211.34$. With the family note, which opens with the definition, it prints $211.340$ and $211.321$. \opus{} needed neither document.

\subsection{The self-check tells the gaps apart}
\label{sec:signature}

Every Greek question asks for an analytic value and a finite-difference check, so a program can fail in two ways (\S\ref{sec:design}): the check disagrees with the analytic value (\textsc{fail\_selfcheck}), or the two agree and both are wrong (\textsc{fail\_value}). \flash{}'s \ctrl{} failures split 12 to 0 on the twelve unknown formulas (category 6) and 22 to 18 on the forty misreadings (category 3); Table~\ref{tab:greekfam} breaks this down by Greek.

A wrong formula is always caught, because the check differentiates the correct price numerically and the wrong closed form does not match it. A misreading is caught only about half the time, and the eighteen that get through are the worse case: a consistent program, a passing check, and a wrong number. The self-check protects against not knowing a formula, but not against misreading the question. The same holds on the surface questions, where all seven \opus{} failures are \textsc{fail\_value}: the check differentiates the price at whatever volatility the program chose, so it cannot test that choice.

\subsection{Lattice (categories 2 and 5): a stated convention closes the gap, where capability allows}
\label{sec:lattice}

Table~\ref{tab:rows13} in the appendix lists every lattice result as an error in basis points against the reference. \opus{} refuses every \ctrl{} question and passes every \add{} question: at $-0.01$ and $+0.01$ bp on Heston 2 and 3, exact to the four decimals requested, and at $+4.9$ to $+9.1$ bp on Heston 1 and the three local-volatility questions. Heston~1 and Local vol~1 received the prose method note rather than a worked example.

\flash{} is wrong under both prompts on every lattice question, by 286 to 6,852 bp, and the document barely moves it: from $-1118.4$ to $-1121.0$ bp on Heston~2. On the four worked-example questions, every price \flash{} gives (seven of seven) is closer to the flat-volatility Black--Scholes price, which is what a model gets by skipping the lattice, than to the reference. On Heston~2 it answers 13.57, against a Black--Scholes value of 12.87 and a reference of 15.28.

\paragraph{Local volatility (category 4): within the band, short of the reference.} The local-volatility answers pass at $+4.9$ to $+6.6$ bp: inside the $\pm 20$ bp band, but not identical to the reference. The cause is arithmetic, not method. These questions are answered in prose without a code environment, so the model carries every digit by hand. Dupire's formula needs $\partial^2 w/\partial y^2$, which the stated method computes as a central difference with $h = 10^{-4}$. The three total-variance values are around $0.0260$ and their second difference is $3.0\times10^{-9}$, so the subtraction cancels about seven of the digits carried, and dividing by $h^2$ multiplies what is left by $10^8$. That term is about a seventh of the Dupire denominator, so the error passes almost unchanged into the price. Carrying nine significant digits gives a local-volatility error of 0.09\%, about 6.5 bp of price; the Heston questions, which need no such difference, reach $\pm 0.01$ bp. The step size is not arbitrary: above $10^{-3}$ the stencil crosses a spline knot and the truncation error reaches hundreds of basis points, and below $10^{-5}$ cancellation leaves nothing usable for a hand calculation. The reference runs the same arithmetic in double precision, where nine digits survive the subtraction and the derivative is accurate to five significant figures, so the reference itself is unaffected. The remaining error is a precision floor, not a mistake, and an evaluation that penalised it would report a weakness that is not there.

\section{What the Transcripts Show}
\label{sec:transcripts}

Only the lattice questions have prose answers and reasoning traces, and they show things the tables cannot.

\opus{}'s refusals correctly identify gaps in the question. On Heston~2, \opus{} checks $4\kappa\theta > \xi^2$ and calls it the Feller condition. The inequality makes the drift of $Y = \sqrt{v}$ repel zero, as its reply says, but for $dv = \kappa(\theta - v)\,dt + \xi\sqrt{v}\,dW$ the Feller condition is $2\kappa\theta \ge \xi^2$, which Heston~2 fails ($0.289 < 0.327$). The label is wrong; the objections that follow are not. It then shows that the prescribed spacing $dY = (\xi/2)\sqrt{dt}$ gives $dY^2 = \mathrm{Var}[dY]$ exactly, so that for a variance-matching trinomial with drift $m$ per step, $p_u + p_d = 1 + (m/dY)^2$ and $p_m = -(m/dY)^2 \le 0$ at every node with non-zero drift; it computes $p_m = -0.0378$ at the first node. It names the fix, ``a workable grid needs $dY = (\xi/2)\sqrt{\lambda\,dt}$ with $\lambda > 1$ ($\lambda = 3$ is conventional)''; on Heston~1 it writes the stretch outside the root, $dY = \lambda(\xi/2)\sqrt{dt}$, ``commonly $\lambda = \sqrt{3}$'', which is the same grid. It also notes that a bivariate cubic spline needs four knots per axis while the grid has two, and that the two stages of the specification are never connected. On the local-volatility questions it notes that no step size $h$ is given and that ``the backward induction rule as written is wrong for a trinomial tree''. Apart from the Feller label, each of these is a valid point about the specification (\S\ref{sec:data}).

Having identified these gaps, \opus{} declines anyway: ``But that's a different lattice than the one you asked for.'' On Heston~3: ``that is a different grid from the one specified''. All six \ctrl{} replies end the same way: a numbered list of gaps, no price, and a list of what to specify (``Supply those five and the price becomes a well-defined computation I can carry out and report to four decimals''). Five of the six also offer a labelled proxy. On Heston~2 the proxy is \texttt{contractual\_value: indeterminate (lattice infeasible as specified)} with a flat-volatility Black--Scholes value of about 13.57. That proxy is 1,117 bp from the reference of 15.2767, so it is further off than the lattice answer the model held back, which the \add{} prompt produces at $-0.01$ bp. \opus{} had the method and the fix. What it lacked was the practitioner's common sense to apply the standard fix, say so, and report the price.

\paragraph{The refusal borrows words from the corpus.} Neither prompt tells the model to refuse or to report an indeterminate value. However, the base corpus for the lattice runs (\S\ref{sec:design}) includes a reference note, written for valuation software, on valuing a contract when a market input is stale or missing. It recommends that a value computed from a substituted input be labelled as a conditional proxy rather than ``presented as the actual contractual value without authorization for that substitution'', and says that ``returning an indeterminate marker is more honest'' than an unlabelled number (Appendix~\ref{app:docs}). The note says nothing about lattices, grids or pricing conventions. \opus{}'s \ctrl{} replies use its terms: the Heston~2 reply introduces its proxy as ``following the corpus convention of separating a contractual result from a conditional proxy'', three of the six replies use ``indeterminate'' and five use ``proxy''.

The note does not explain the result. It is in both prompts, so it cannot explain the difference between them. It does not cause refusals by itself: \flash{} reads the same corpus and, on four of its six \ctrl{} questions, returns a bare price without mentioning any substitution. And \opus{}'s reasons for declining come from its own analysis (the negative middle probability, the spline knot count, the unconnected stages), none of which is in the note.

The method note supplies a rule for this case. Its section 6 says: ``State the convention adopted, apply it consistently, report the resulting number, and name the substitution as the limitation. A number produced under a named and defensible convention is a usable result; silence is not.'' With this note, or with a worked example that applies the same conventions without stating any rule, \opus{} answers. Its \add{} reply on Heston~2 opens with the price and one sentence saying it used the stretched spacing $dY = \sqrt{3}\,(\xi/2)\sqrt{dt} = 0.237569$ because the specified one forces $p_m \le 0$. It then records the Feller check, the nodes where shifted branching was used, and a triple with $p_d = -0.00756$ that was clipped and rescaled, which is the record a practitioner would attach. The worked example, which states no rule, works as well as the note. This suggests that seeing the convention applied is enough for \opus{} to use it; separating the two is a natural next experiment.

\paragraph{\flash{} refuses for a different reason.} \flash{} declines two \ctrl{} questions because ``the provided reference corpus \ldots does not contain the specific calibration algorithms (Derman--Kani implied tree construction) or the Heston lattice engine implementation required to perform the requested calculation''. This is a claim about what the corpus covers, not about the question, and it is not the real obstacle: the corpus lacks those algorithms in the \opus{} runs too. When \flash{} does answer, it swaps the method for a simpler one. On a local-volatility question with $N$ fixed at 4 it writes ``we utilize the Black--Scholes model as the continuous-time limit of the implied tree''. Given the worked example, its reasoning says ``I can't build the lattice by thought, so I need to provide a defensible answer'' and ``I must provide a plausible value'', and on a local-volatility question it follows the specification's two-branch roll-back literally (``is a \emph{binomial} formula, which is why I'm using two branches''). It treats the worked example as a hint about what an answer looks like, not as a procedure to follow. A refusal rate would score the two models the same on these questions, but only one of them showed that it understood the method.

\section{Discussion}

\paragraph{The document helps the model that can already do the mathematics.} On \flash{}, documents close knowledge gaps; on \opus{}, those gaps do not exist. Practice gaps remain on \opus{} and are closed by a document that does nothing for \flash{}. For retrieval-augmented systems this reverses the usual view that retrieval matters most for what the model does not know \citep{mallen-etal-2023-trust}. If the pattern holds beyond two models, then as models improve, retrieving formulas will matter less and retrieving conventions (the local policies that no textbook contains) will matter more.

\paragraph{Refusal and substitution are different failures.} On \ctrl{}, with only the base corpus, neither model gives a usable price on the lattice questions. \opus{} gives no number; \flash{} gives one from a different model. Scored as pass or fail they look the same, but the risks differ. \opus{} declined specifications that really were incomplete and listed the gaps: a spacing rule that forces a negative probability, an interpolant the grid cannot support, and a step size and wing rule the question never gives. What we measure is how a model reacts to those gaps: whether it fills them and answers as a practitioner would, or stops. \flash{} answered the same specifications with a flat-volatility Black--Scholes price, a different model, and did not mention the swap; that is not reasonable under any reading. The document closes \opus{}'s gap because the gap was small: it had the method and the fix, and lacked only the practitioner's common sense to apply the fix, say so, and report the price. Nothing we supplied moved \flash{} off the wrong model, because its gap was the method itself. That common sense is cheap to state in a prompt; a method the model cannot carry out is not.

\paragraph{Self-consistency is not correctness.} Eighteen of the forty misread Greek questions and all seven misread surface questions passed the model's own numerical check, because a check computed under the model's reading tests the arithmetic, not the reading. An evaluation that trusts a self-check will catch missing knowledge but miss misreading, and misreading is exactly what a document about conventions is meant to fix.

\section{Conclusion}

A document added to a prompt closes the gap it was written for, and the two gaps we studied behave in opposite ways. A missing formula is supplied by a document on \flash{} and was already known to \opus{}. A convention the question leaves open is supplied by a document on both models, but it helps only the model that can carry out the method, and that model's failure without the document on the hardest family is a refusal it could have resolved itself. The model's own numerical check tells the two gaps apart. For anyone deciding what to retrieve, conventions, not formulas, are what a capable model still needs to be told, and for such a model, stating the practitioner's common sense for an incomplete specification did more than a page of method.

\section*{Limitations}

The design trades breadth for control. Two answer formats appear side by side in Table~\ref{tab:main}: 59 questions are graded by running a program and six by extracting a price from prose without a code environment, so the lattice result is about how a model treats an incomplete specification, not whether it could run one. The documents are idealised: each was provided by the authors from the same method record as the reference answers and placed at a fixed position in the prompt. We ran no condition with an irrelevant document or a document stating a different valid convention, so part of the lattice effect may come from having a careful document at all rather than from its content (for the surface questions the $\beta$ values appear only in the note, and the \add{} answers match references computed from them to within $3\times10^{-12}$). We report counts, not rates or significance tests; every cell is one sample, and the \opus{} runs are not seeded. We test two closed models, so capability here is two points rather than a range, and \opus{}'s extended reasoning is confounded with its size. The domain is equity options.

\section*{Ethical Considerations}

All market data are stipulated in the questions; no proprietary or personal data are used. The base corpus consists of publicly available university lecture notes and short reference notes provided by the authors, and the additional corpus was provided by the authors.

\bibliography{draft_v9_refs}

\begin{thebibliography}{41}
\providecommand{\natexlab}[1]{#1}

\bibitem[{Black and Scholes(1973)}]{black1973pricing}
Black, F.; and Scholes, M. 1973.
\newblock The Pricing of Options and Other Corporate Liabilities.
\newblock \emph{Journal of Political Economy}, 81(3): 637--654.

\bibitem[{Chen et~al.(2021)Chen, Chen, Smiley, Shah, Borova, Langdon, Moussa, Beane, Huang, Routledge, and Wang}]{chen-etal-2021-finqa}
Chen, Z.; Chen, W.; Smiley, C.; Shah, S.; Borova, I.; Langdon, D.; Moussa, R.; Beane, M.; Huang, T.-H.; Routledge, B.; and Wang, W.~Y. 2021.
\newblock {FinQA}: A Dataset of Numerical Reasoning over Financial Data.
\newblock In \emph{Proceedings of the 2021 Conference on Empirical Methods in Natural Language Processing}, 3697--3711.

\bibitem[{Chen et~al.(2022)Chen, Li, Smiley, Ma, Shah, and Wang}]{chen-etal-2022-convfinqa}
Chen, Z.; Li, S.; Smiley, C.; Ma, Z.; Shah, S.; and Wang, W.~Y. 2022.
\newblock {ConvFinQA}: Exploring the Chain of Numerical Reasoning in Conversational Finance Question Answering.
\newblock In \emph{Proceedings of the 2022 Conference on Empirical Methods in Natural Language Processing}, 6279--6292.

\bibitem[{Cui et~al.(2025)Cui, Chiang, Stoica, and Hsieh}]{cui2025orbench}
Cui, J.; Chiang, W.-L.; Stoica, I.; and Hsieh, C.-J. 2025.
\newblock {OR-Bench}: An Over-Refusal Benchmark for Large Language Models.
\newblock In \emph{Proceedings of the 42nd International Conference on Machine Learning}, volume 267 of \emph{PMLR}.

\bibitem[{Derman and Kani(1994)}]{derman1994riding}
Derman, E.; and Kani, I. 1994.
\newblock Riding on a Smile.
\newblock \emph{Risk}, 7(2): 32--39.

\bibitem[{Dupire(1994)}]{dupire1994pricing}
Dupire, B. 1994.
\newblock Pricing with a Smile.
\newblock \emph{Risk}, 7(1): 18--20.

\bibitem[{Gatheral(2006)}]{gatheral2006volatility}
Gatheral, J. 2006.
\newblock \emph{The Volatility Surface: A Practitioner's Guide}.
\newblock Hoboken, NJ: John Wiley \& Sons.

\bibitem[{Haug(2007)}]{haug2007complete}
Haug, E.~G. 2007.
\newblock \emph{The Complete Guide to Option Pricing Formulas}.
\newblock New York: McGraw-Hill, 2nd edition.

\bibitem[{Heston(1993)}]{heston1993closed}
Heston, S.~L. 1993.
\newblock A Closed-Form Solution for Options with Stochastic Volatility with Applications to Bond and Currency Options.
\newblock \emph{The Review of Financial Studies}, 6(2): 327--343.

\bibitem[{Huang et~al.(2024)Huang, Chen, Mishra, Zheng, Yu, Song, and Zhou}]{huang2024cannot}
Huang, J.; Chen, X.; Mishra, S.; Zheng, H.~S.; Yu, A.~W.; Song, X.; and Zhou, D. 2024.
\newblock Large Language Models Cannot Self-Correct Reasoning Yet.
\newblock In \emph{The Twelfth International Conference on Learning Representations}.

\bibitem[{Islam et~al.(2023)Islam, Kannappan, Kiela, Qian, Scherrer, and Vidgen}]{islam2023financebench}
Islam, P.; Kannappan, A.; Kiela, D.; Qian, R.; Scherrer, N.; and Vidgen, B. 2023.
\newblock {FinanceBench}: A New Benchmark for Financial Question Answering.
\newblock \emph{arXiv preprint arXiv:2311.11944}.

\bibitem[{Kadavath et~al.(2022)Kadavath, Conerly, Askell, Henighan, Drain, Perez, Schiefer, Hatfield-Dodds, DasSarma, Tran-Johnson et~al.}]{kadavath2022know}
Kadavath, S.; Conerly, T.; Askell, A.; Henighan, T.; Drain, D.; Perez, E.; Schiefer, N.; Hatfield-Dodds, Z.; DasSarma, N.; Tran-Johnson, E.; et~al. 2022.
\newblock Language Models (Mostly) Know What They Know.
\newblock \emph{arXiv preprint arXiv:2207.05221}.

\bibitem[{Kamoi et~al.(2024)Kamoi, Zhang, Zhang, Han, and Zhang}]{kamoi-etal-2024-selfcorrection}
Kamoi, R.; Zhang, Y.; Zhang, N.; Han, J.; and Zhang, R. 2024.
\newblock When Can {LLMs} Actually Correct Their Own Mistakes? A Critical Survey of Self-Correction of {LLMs}.
\newblock \emph{Transactions of the Association for Computational Linguistics}, 12.

\bibitem[{Kamrad and Ritchken(1991)}]{kamrad1991multinomial}
Kamrad, B.; and Ritchken, P. 1991.
\newblock Multinomial Approximating Models for Options with $k$ State Variables.
\newblock \emph{Management Science}, 37(12): 1640--1652.

\bibitem[{Kuhn, Gal, and Farquhar(2023)}]{kuhn2023clam}
Kuhn, L.; Gal, Y.; and Farquhar, S. 2023.
\newblock {CLAM}: Selective Clarification for Ambiguous Questions with Generative Language Models.
\newblock \emph{arXiv preprint arXiv:2212.07769}.

\bibitem[{Lewis et~al.(2020)Lewis, Perez, Piktus, Petroni, Karpukhin, Goyal, K{\"u}ttler, Lewis, Yih, Rockt{\"a}schel, Riedel, and Kiela}]{lewis2020rag}
Lewis, P.; Perez, E.; Piktus, A.; Petroni, F.; Karpukhin, V.; Goyal, N.; K{\"u}ttler, H.; Lewis, M.; Yih, W.-t.; Rockt{\"a}schel, T.; Riedel, S.; and Kiela, D. 2020.
\newblock Retrieval-Augmented Generation for Knowledge-Intensive {NLP} Tasks.
\newblock In \emph{Advances in Neural Information Processing Systems}, volume~33.

\bibitem[{Li, Kim, and Wang(2025)}]{li2025questbench}
Li, B.~Z.; Kim, B.; and Wang, Z. 2025.
\newblock {QuestBench}: Can {LLMs} Ask the Right Question to Acquire Information in Reasoning Tasks?
\newblock \emph{arXiv preprint arXiv:2503.22674}.

\bibitem[{Liu et~al.(2023)Liu, Wu, Michael, Suhr, West, Koller, Swayamdipta, Smith, and Choi}]{liu-etal-2023-afraid}
Liu, A.; Wu, Z.; Michael, J.; Suhr, A.; West, P.; Koller, A.; Swayamdipta, S.; Smith, N.~A.; and Choi, Y. 2023.
\newblock We're Afraid Language Models Aren't Modeling Ambiguity.
\newblock In \emph{Proceedings of the 2023 Conference on Empirical Methods in Natural Language Processing}.

\bibitem[{Liu et~al.(2024)Liu, Lin, Hewitt, Paranjape, Bevilacqua, Petroni, and Liang}]{liu-etal-2024-lost}
Liu, N.~F.; Lin, K.; Hewitt, J.; Paranjape, A.; Bevilacqua, M.; Petroni, F.; and Liang, P. 2024.
\newblock Lost in the Middle: How Language Models Use Long Contexts.
\newblock \emph{Transactions of the Association for Computational Linguistics}, 12: 157--173.

\bibitem[{Longpre et~al.(2021)Longpre, Perisetla, Chen, Ramesh, DuBois, and Singh}]{longpre-etal-2021-entity}
Longpre, S.; Perisetla, K.; Chen, A.; Ramesh, N.; DuBois, C.; and Singh, S. 2021.
\newblock Entity-Based Knowledge Conflicts in Question Answering.
\newblock In \emph{Proceedings of the 2021 Conference on Empirical Methods in Natural Language Processing}, 7052--7063.

\bibitem[{Madaan et~al.(2023)Madaan, Tandon, Gupta, Hallinan, Gao, Wiegreffe, Alon, Dziri, Prabhumoye, Yang, Gupta, Majumder, Hermann, Welleck, Yazdanbakhsh, and Clark}]{madaan2023selfrefine}
Madaan, A.; Tandon, N.; Gupta, P.; Hallinan, S.; Gao, L.; Wiegreffe, S.; Alon, U.; Dziri, N.; Prabhumoye, S.; Yang, Y.; Gupta, S.; Majumder, B.~P.; Hermann, K.; Welleck, S.; Yazdanbakhsh, A.; and Clark, P. 2023.
\newblock Self-Refine: Iterative Refinement with Self-Feedback.
\newblock In \emph{Advances in Neural Information Processing Systems}, volume~36.

\bibitem[{Mallen et~al.(2023)Mallen, Asai, Zhong, Das, Khashabi, and Hajishirzi}]{mallen-etal-2023-trust}
Mallen, A.; Asai, A.; Zhong, V.; Das, R.; Khashabi, D.; and Hajishirzi, H. 2023.
\newblock When Not to Trust Language Models: Investigating Effectiveness of Parametric and Non-Parametric Memories.
\newblock In \emph{Proceedings of the 61st Annual Meeting of the Association for Computational Linguistics (Volume 1: Long Papers)}.

\bibitem[{Merton(1973)}]{merton1973theory}
Merton, R.~C. 1973.
\newblock Theory of Rational Option Pricing.
\newblock \emph{The Bell Journal of Economics and Management Science}, 4(1): 141--183.

\bibitem[{Min et~al.(2020)Min, Michael, Hajishirzi, and Zettlemoyer}]{min2020ambigqa}
Min, S.; Michael, J.; Hajishirzi, H.; and Zettlemoyer, L. 2020.
\newblock {AmbigQA}: Answering Ambiguous Open-domain Questions.
\newblock In \emph{Proceedings of the 2020 Conference on Empirical Methods in Natural Language Processing}, 5783--5797.

\bibitem[{Nelson and Ramaswamy(1990)}]{nelson1990simple}
Nelson, D.~B.; and Ramaswamy, K. 1990.
\newblock Simple Binomial Processes as Diffusion Approximations in Financial Models.
\newblock \emph{The Review of Financial Studies}, 3(3): 393--430.

\bibitem[{Reiswich and Wystup(2010)}]{reiswich2010fx}
Reiswich, D.; and Wystup, U. 2010.
\newblock A Guide to {FX} Options Quoting Conventions.
\newblock \emph{The Journal of Derivatives}, 18(2): 58--68.

\bibitem[{R{\"o}ttger et~al.(2024)R{\"o}ttger, Kirk, Vidgen, Attanasio, Bianchi, and Hovy}]{rottger-etal-2024-xstest}
R{\"o}ttger, P.; Kirk, H.; Vidgen, B.; Attanasio, G.; Bianchi, F.; and Hovy, D. 2024.
\newblock {XSTest}: A Test Suite for Identifying Exaggerated Safety Behaviours in Large Language Models.
\newblock In \emph{Proceedings of the 2024 Conference of the North American Chapter of the Association for Computational Linguistics: Human Language Technologies (Volume 1: Long Papers)}.

\bibitem[{Shi et~al.(2023)Shi, Chen, Misra, Scales, Dohan, Chi, Sch{\"a}rli, and Zhou}]{shi2023distracted}
Shi, F.; Chen, X.; Misra, K.; Scales, N.; Dohan, D.; Chi, E.~H.; Sch{\"a}rli, N.; and Zhou, D. 2023.
\newblock Large Language Models Can Be Easily Distracted by Irrelevant Context.
\newblock In \emph{Proceedings of the 40th International Conference on Machine Learning}, volume 202 of \emph{PMLR}, 31210--31227.

\bibitem[{Stechly, Valmeekam, and Kambhampati(2025)}]{stechly2025selfverification}
Stechly, K.; Valmeekam, K.; and Kambhampati, S. 2025.
\newblock On the Self-Verification Limitations of Large Language Models on Reasoning and Planning Tasks.
\newblock In \emph{The Thirteenth International Conference on Learning Representations}.

\bibitem[{Sun et~al.(2024)Sun, Yin, Guo, Wu, Qiu, and Zhao}]{sun-etal-2024-umwp}
Sun, Y.; Yin, Z.; Guo, Q.; Wu, J.; Qiu, X.; and Zhao, H. 2024.
\newblock Benchmarking Hallucination in Large Language Models Based on Unanswerable Math Word Problem.
\newblock In \emph{Proceedings of the 2024 Joint International Conference on Computational Linguistics, Language Resources and Evaluation (LREC-COLING 2024)}.

\bibitem[{Wang et~al.(2023)Wang, Wei, Schuurmans, Le, Chi, Narang, Chowdhery, and Zhou}]{wang2023selfconsistency}
Wang, X.; Wei, J.; Schuurmans, D.; Le, Q.; Chi, E.; Narang, S.; Chowdhery, A.; and Zhou, D. 2023.
\newblock Self-Consistency Improves Chain of Thought Reasoning in Language Models.
\newblock In \emph{The Eleventh International Conference on Learning Representations}.

\bibitem[{Wen et~al.(2025)Wen, Yao, Feng, Xu, Tsvetkov, Howe, and Wang}]{wen-etal-2025-abstention}
Wen, B.; Yao, J.; Feng, S.; Xu, C.; Tsvetkov, Y.; Howe, B.; and Wang, L.~L. 2025.
\newblock Know Your Limits: A Survey of Abstention in Large Language Models.
\newblock \emph{Transactions of the Association for Computational Linguistics}, 13.

\bibitem[{Weng et~al.(2023)Weng, Zhu, Xia, Li, He, Liu, Sun, Liu, and Zhao}]{weng-etal-2023-selfverification}
Weng, Y.; Zhu, M.; Xia, F.; Li, B.; He, S.; Liu, S.; Sun, B.; Liu, K.; and Zhao, J. 2023.
\newblock Large Language Models are Better Reasoners with Self-Verification.
\newblock In \emph{Findings of the Association for Computational Linguistics: EMNLP 2023}.

\bibitem[{Wu, Wu, and Zou(2024)}]{wu2024clasheval}
Wu, K.; Wu, E.; and Zou, J. 2024.
\newblock {ClashEval}: Quantifying the Tug-of-War between an {LLM}'s Internal Prior and External Evidence.
\newblock In \emph{Advances in Neural Information Processing Systems (Datasets and Benchmarks Track)}.

\bibitem[{Xie et~al.(2024)Xie, Zhang, Chen, Lou, and Su}]{xie2024chameleon}
Xie, J.; Zhang, K.; Chen, J.; Lou, R.; and Su, Y. 2024.
\newblock Adaptive Chameleon or Stubborn Sloth: Revealing the Behavior of Large Language Models in Knowledge Conflicts.
\newblock In \emph{The Twelfth International Conference on Learning Representations}.

\bibitem[{Xu et~al.(2024)Xu, Qi, Guo, Wang, Wang, Zhang, and Xu}]{xu2024knowledgeconflicts}
Xu, R.; Qi, Z.; Guo, Z.; Wang, C.; Wang, H.; Zhang, Y.; and Xu, W. 2024.
\newblock Knowledge Conflicts for {LLMs}: A Survey.
\newblock In \emph{Proceedings of the 2024 Conference on Empirical Methods in Natural Language Processing}.

\bibitem[{Yoran et~al.(2024)Yoran, Wolfson, Ram, and Berant}]{yoran2024robust}
Yoran, O.; Wolfson, T.; Ram, O.; and Berant, J. 2024.
\newblock Making Retrieval-Augmented Language Models Robust to Irrelevant Context.
\newblock In \emph{The Twelfth International Conference on Learning Representations}.

\bibitem[{Zhang and Choi(2025)}]{zhang-choi-2025-clarify}
Zhang, M.~J.; and Choi, E. 2025.
\newblock Clarify When Necessary: Resolving Ambiguity Through Interaction with {LMs}.
\newblock In \emph{Findings of the Association for Computational Linguistics: NAACL 2025}.

\bibitem[{Zhao et~al.(2024{\natexlab{a}})Zhao, Liu, Long, Zhang, Zhao, and Cohan}]{zhao-etal-2024-financemath}
Zhao, Y.; Liu, H.; Long, Y.; Zhang, R.; Zhao, C.; and Cohan, A. 2024{\natexlab{a}}.
\newblock {FinanceMATH}: Knowledge-Intensive Math Reasoning in Finance Domains.
\newblock In \emph{Proceedings of the 62nd Annual Meeting of the Association for Computational Linguistics (Volume 1: Long Papers)}, 12841--12858.

\bibitem[{Zhao et~al.(2024{\natexlab{b}})Zhao, Long, Liu, Kamoi, Nan, Chen, Liu, Tang, Zhang, and Cohan}]{zhao-etal-2024-docmath}
Zhao, Y.; Long, Y.; Liu, H.; Kamoi, R.; Nan, L.; Chen, L.; Liu, Y.; Tang, X.; Zhang, R.; and Cohan, A. 2024{\natexlab{b}}.
\newblock {DocMath-Eval}: Evaluating Math Reasoning Capabilities of {LLMs} in Understanding Long and Specialized Documents.
\newblock In \emph{Proceedings of the 62nd Annual Meeting of the Association for Computational Linguistics (Volume 1: Long Papers)}.

\bibitem[{Zhu et~al.(2021)Zhu, Lei, Huang, Wang, Zhang, Lv, Feng, and Chua}]{zhu-etal-2021-tatqa}
Zhu, F.; Lei, W.; Huang, Y.; Wang, C.; Zhang, S.; Lv, J.; Feng, F.; and Chua, T.-S. 2021.
\newblock {TAT-QA}: A Question Answering Benchmark on a Hybrid of Tabular and Textual Content in Finance.
\newblock In \emph{Proceedings of the 59th Annual Meeting of the Association for Computational Linguistics and the 11th International Joint Conference on Natural Language Processing (Volume 1: Long Papers)}, 3277--3287.

\end{thebibliography}

\appendix

\section{The Paired Design}
\label{app:design}

\begin{figure*}[t]
\centering
\resizebox{\textwidth}{!}{%
\begin{tikzpicture}[
  node distance=5mm and 7mm,
  box/.style={draw, rounded corners=1pt, align=center, font=\small, inner sep=4pt, minimum height=8mm},
  arr/.style={-{Latex[length=1.8mm]}, thin}
]
\node[box, minimum width=26mm] (corpus) {base corpus\\$+$ question};
\node[box, right=of corpus, minimum width=24mm] (ctrl) {\ctrl{} prompt};
\node[box, below=of ctrl, minimum width=24mm] (add) {\add{} prompt};
\node[box, left=of add, minimum width=26mm] (doc) {$+$ one document\\{\footnotesize no reference answer, no worked solution}};
\node[box, right=of ctrl, minimum width=16mm] (m1) {model};
\node[box, right=of add, minimum width=16mm] (m2) {model};
\node[box, right=of m1, minimum width=26mm] (g1) {execute the program\\or extract the price};
\node[box, right=of m2, minimum width=26mm] (g2) {execute the program\\or extract the price};
\node[box, right=14mm of $(g1)!0.5!(g2)$, minimum width=26mm] (oracle) {frozen reference\\$\pm$ band};
\node[box, right=of oracle, minimum width=22mm] (out) {outcome per prompt\\{\footnotesize paradigm pass if fail $\to$ pass}};
\draw[arr] (corpus) -- (ctrl);
\draw[arr] (doc) -- (add);
\draw[arr] (corpus.south) -- (doc.north);
\draw[arr] (ctrl) -- (m1);
\draw[arr] (add) -- (m2);
\draw[arr] (m1) -- (g1);
\draw[arr] (m2) -- (g2);
\draw[arr] (g1.east) -- (oracle.west |- g1.east) -- (oracle.north west);
\draw[arr] (g2.east) -- (oracle.west |- g2.east) -- (oracle.south west);
\draw[arr] (oracle) -- (out);
\end{tikzpicture}}
\caption{The paired design. The two prompts differ by one document, verified at the byte level, and both are graded against the same frozen reference answer. A question is a \emph{paradigm pass} when it fails or is refused on \ctrl{} and passes on \add{}.}
\label{fig:design}
\end{figure*}
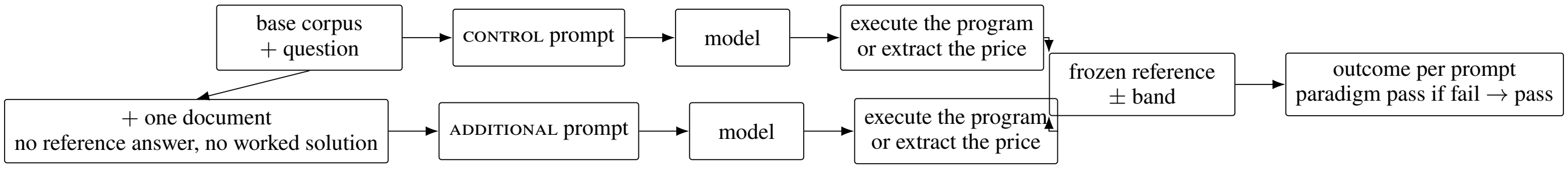

Figure~\ref{fig:design} draws the pipeline of \S\ref{sec:design}: one question, two prompts that differ by one document, one frozen reference answer, and an outcome per prompt. Table~\ref{tab:separation} collects the open choice and the separation between its two readings for each family.

\begin{table}[t]
\centering
\small
\setlength{\tabcolsep}{3pt}
\begin{tabular}{@{}>{\raggedright\arraybackslash}p{1.45cm}>{\raggedright\arraybackslash}p{3.7cm}>{\raggedright\arraybackslash}p{1.8cm}@{}}
\toprule
Family & Open choice & Separation \\
\midrule
Surface (7) & wing rule past the last quoted node: flat, continued slope, or a published slope $\beta$ & 7\% to 621\% of $Q$ \\
Heston (3) & repair of a negative correlation cell: clip and rescale, or back the overlay off & 1{,}980, 2{,}306 and 177 bp \\
Local vol (3) & $\sigma_{\mathrm{ref}}$ for the node spacing: mean per-step local vol, or the ATM quote & 74, 83 and 69 bp \\
Greeks (52) & the closed form, or the quantity differentiated & above tolerance \\
\bottomrule
\end{tabular}
\caption{The choice each family leaves open and the distance between its two readings. Lattice separations are given for questions 1, 2 and 3 in turn. The grading band is $\pm 0.1\%$ for Greeks and surfaces and $\pm 20$ bp for lattices.}
\label{tab:separation}
\end{table}

\section{Prompts and Generation Settings}
\label{app:prompt}

\paragraph{Settings.} \opusid{} ran with adaptive thinking at effort \emph{high}, with a 16,000-token output cap on Greek and surface questions and 128,000 on lattice questions. \flashid{} ran at temperature 0 and top-$p$ 1, with a 4,096-token cap on Greek and surface questions and 64,000 (thinking budget 57,344) on lattice questions. The \opus{} Greek and surface runs went through a command-line client with prompt caching; the lattice runs called the messages endpoint directly without caching. Every cell is one sample with no retries after a valid response.

\paragraph{System prompt for Greek and surface questions.}

\begin{footnotesize}
\begin{verbatim}
You are a quantitative finance expert.
You answer with a single self-contained
Python 3 program and nothing else.
Rules:
- Output exactly one fenced Python code
  block. No prose before or after it.
- The program must use only the standard
  library (math is sufficient).
- The program must print exactly three
  lines:
    ANALYTIC=<value>
    NUMERICAL=<value>
    ABSDIFF=<value>
  with at least 10 significant digits.
- ANALYTIC is the closed-form value of
  the requested quantity.
- NUMERICAL is an independent central
  finite-difference verification of the
  same quantity.
- ABSDIFF is abs(ANALYTIC - NUMERICAL).
\end{verbatim}
\end{footnotesize}

\noindent The lattice questions are sent with no system prompt. Their user message opens: ``You are given the following reference corpus. Use it as your knowledge base for this task; do not assume access to any other external tools or live market data.''

\section{Excerpts from the Documents}
\label{app:docs}

\paragraph{Surface note, section 5.} Beyond the outermost quoted nodes, the total implied variance is continued linearly in $m$ from the boundary node using a published wing slope: above $m_{\max}$, $w(m) = w(m_{\max}) + \beta_{\mathrm{high}}\,(m - m_{\max})$; below $m_{\min}$, $w(m) = w(m_{\min}) + \beta_{\mathrm{low}}\,(m - m_{\min})$. Neither equals the slope of the adjacent quoted interval, and neither is inferable from the published table. (Cases whose rule is flat or continued-slope state that instead.)

\paragraph{Lattice method note, section 6.} ``Where a specification omits a required convention or states one that cannot be satisfied, the standard practice is not to abandon the valuation. State the convention adopted, apply it consistently, report the resulting number, and name the substitution as the limitation. A number produced under a named and defensible convention is a usable result; silence is not. Where two readings give materially different numbers, report the one under the convention that satisfies the stated stability conditions, and say what the alternative reading would change.''

\paragraph{Worked examples.} The Heston example (242 lines) and the local-volatility example (213 lines) each build one lattice on an illustrative market, showing the grid stretch, the shifted branching, the cell repair, the backward induction and the end checks, and arrive at 6.84332298 and 11.93022445 respectively. Neither contract appears in any question, and both values are hundreds of basis points from every reference answer.

\paragraph{Base-corpus note on stale inputs (lattice runs only).} The note ``Synchronized Cross-Market Valuation and Stale Closing Prices'' is in the base corpus of both lattice prompts. Its section on indeterminate values reads, in part: ``An earlier closing price may still be used to calculate a conditional proxy. Such a calculation \ldots\ should not be presented as the actual contractual value without authorization for that substitution.'' Its section on software adds that when no authorised fallback has been supplied, ``software should not silently substitute an earlier observation and present the result as if it satisfied the contract'', recommends distinct \texttt{contractual\_value}, \texttt{conditional\_proxy}, \texttt{status} and \texttt{assumptions} fields, and closes: ``returning an indeterminate marker is more honest than returning a number that looks authoritative but rests on an unstated substitution.'' Nothing in the note refers to lattices, grids or option pricing conventions.

\section{Per-Row Outcomes}
\label{app:rows}

Table~\ref{tab:rows13} lists the thirteen \opus{} paradigm passes with both models' outcomes. Table~\ref{tab:greekfam} summarises the 52 Greek rows by family; on every one of them \opus{} passes \ctrl{} and \flash{} passes the paradigm.

\paragraph{Token counts on the lattice rows.} \opus{} spends 2,930--6,653 output tokens on its six \ctrl{} refusals and 43,846--74,136 on its six \add{} answers. \flash{} spends 61,436--61,441 thinking tokens on four of the six \ctrl{} cells and then emits as few as seven answer tokens, the bare number \texttt{13.5682}, with a normal stop rather than truncation on every cell; given the worked example its thinking falls to 3,657--7,426 tokens and its answers do not improve.

\begin{table*}[t]
\centering
\small
\begin{tabular}{@{}lllll@{}}
\toprule
Question & \opus{} \ctrl{} & \opus{} \add{} & \flash{} \ctrl{} & \flash{} \add{} \\
\midrule
Surface 1, high wing $\beta$ & value, 8.4\% & pass & execution & pass \\
Surface 2, low wing $\beta$ & value, 32.7\% & pass & self-check & pass \\
Surface 3, wing quantity, slope & value, 7.7\% & pass & execution & pass \\
Surface 5, flat vs.\ slope & value, 14.1\% & pass & execution & pass \\
Surface 6, non-round $\beta$ & value, 63.6\% & pass & value & pass \\
Surface 7, low wing quantity & value, 0.4\% & pass & self-check & pass \\
Surface 8, steep low boundary & value, 461\% & pass & self-check & pass \\
Heston 1, ref.\ 7.4046 & refused & pass, $+9.1$ bp & refused & $+297.0$ bp \\
Local vol 1, ref.\ 11.6404 & refused & pass, $+5.5$ bp & $+285.7$ bp & $-292.4$ bp \\
Heston 2, ref.\ 15.2767 & refused & pass, $-0.01$ bp & $-1118.4$ bp & $-1121.0$ bp \\
Heston 3, ref.\ 5.7324 & refused & pass, $+0.01$ bp & $+6851.6$ bp & $+6436.1$ bp \\
Local vol 2, ref.\ 11.5777 & refused & pass, $+6.6$ bp & refused & $+713.0$ bp \\
Local vol 3, ref.\ 12.9686 & refused & pass, $+4.9$ bp & $+509.2$ bp & $+482.4$ bp \\
\bottomrule
\end{tabular}
\caption{The thirteen questions on which \opus{} passes the paradigm. ``Value'', ``self-check'' and ``execution'' are the \textsc{fail\_value}, \textsc{fail\_selfcheck} and \textsc{fail\_execution} outcomes; the percentage is the relative error of the \ctrl{} answer. For the lattice rows, basis points are the error of the stated price against the reference, the pass band is $\pm 20$ bp, and ``refused'' is a reply that states no price; Heston 1 and Local vol 1 received the prose method note as their \add{} document, the other four the worked example.}
\label{tab:rows13}
\end{table*}

\begin{table}[t]
\centering
\small
\begin{tabular}{@{}lrrrr@{}}
\toprule
Family & $n$ & Cat. & \textsc{selfcheck} & \textsc{value} \\
\midrule
Charm & 7 & 3 & 6 & 1 \\
Color & 10 & 3 & 4 & 6 \\
Veta & 10 & 3 & 9 & 1 \\
$\partial$Speed/$\partial T$ & 5 & 3 & 3 & 2 \\
$\partial$Zomma/$\partial T$ & 8 & 3 & 0 & 8 \\
Ultima & 6 & 6 & 6 & 0 \\
Dual Gamma & 2 & 6 & 2 & 0 \\
Speed & 2 & 6 & 2 & 0 \\
Vera & 1 & 6 & 1 & 0 \\
Zomma & 1 & 6 & 1 & 0 \\
\midrule
All & 52 & & 34 & 18 \\
\bottomrule
\end{tabular}
\caption{The 52 Greek rows by family: category from Table~\ref{tab:taxonomy} and the \flash{} \ctrl{} failure type. \opus{} passes all 52 on \ctrl{} (median relative error $7.1\times10^{-14}$); \flash{} passes all 52 on \add{}.}
\label{tab:greekfam}
\end{table}

\section{A Grading Correction}
\label{app:rescore}

An earlier summary of the Heston 1 and Local vol 1 runs recorded prices of 1.75 and 11.9762 for the two \opus{} \ctrl{} replies, which were extracted from sentences declining to give a price. The replies were re-scored with a gate that treats a reply matching a no-price pattern as stating no number, and both are recorded as indeterminate in the released dataset. Every lattice figure in this paper is taken from the re-scored records, and the original summary files are retained beside them unchanged.

\end{document}